\documentclass[
  aps,
  superscriptaddress,
]{revtex4-2}

\usepackage{float}
\usepackage{amsmath,amssymb}
\usepackage{bbm}

\usepackage{enumitem}

\usepackage{siunitx}
\usepackage{physics}
\usepackage{listings}
\usepackage{xcolor}

\usepackage{graphicx,adjustbox}
\graphicspath{{images/}}

\usepackage[hidelinks]{hyperref}

\usepackage{cleveref}
\crefname{figure}{Fig.}{Figures}
\crefname{table}{Tab.}{Tables}
\crefname{section}{Sec.}{Sections}
\crefname{equation}{Eq.}{Equations}
\crefname{algorithm}{Algorithm}{Algorithms}

\newcommand{\vq}[1]{\vb*{#1}}
\newcommand{\mq}[1]{\vb{#1}}
\newcommand{\transp}{^\top}
\newcommand{\iprodEucl}[2]{#1\transp#2}
\newcommand{\inv}{^{-1}}

\newcommand{\sev}{s}
\newcommand{\nps}{S_1}

\newcommand{\rfftq}[1]{\tilde{#1}}
\newcommand{\iprod}[2]{(#1|#2)}
\newcommand{\iprodF}[2]{\braket*{#1}{#2}}
\newcommand{\nc}{R}
\newcommand{\gm}{G}
\newcommand{\projdat}{\delta}
\newcommand{\projsev}{\sigma}

\newcommand{\bl}{b}
\newcommand{\nth}[1]{^{(#1)}}
\newcommand{\ofph}{\hat A_0}
\newcommand{\gofph}{\hat A}
\newcommand{\Prate}{R} 
\newcommand{\Pdecay}{\tau} 
\newcommand{\Pamp}{B} 
\newcommand{\biasScale}{\zeta}

\newcommand{\e}{e}
\newcommand{\mdef}{\equiv}

\newcommand{\EV}[2][]{\mathrm{E}_{#1}\qty[#2]}
\newcommand{\EVnors}[2][]{\mathrm{E}_{#1}[#2]}
\newcommand{\Var}[1]{\mathrm{Var}\qty[#1]}
\newcommand{\Varnors}[1]{\mathrm{Var}[#1]}

\newcommand{\Signors}[1]{\sigma[#1]}

\newcommand{\lh}{\Lambda}
\newcommand{\llh}{\lambda}

\newcommand{\iron}{$^{55}$Fe}

\newcommand{\figleft}{\textbf{Left:}~}

\newcommand{\figright}{\textbf{Right:}~}

\newcommand{\numpy}{\texttt{numpy}~\cite{Harris2020}}

\usepackage[acronym]{glossaries-extra}
\setabbreviationstyle[acronym]{long-short}
\glsdisablehyper
\newacronym{dm}{DM}{dark matter}
\newacronym{cevns}{CE$\nu$NS}{coherent elastic neutrino nucleus scattering}

\newacronym{tes}{TES}{transition edge sensor}
\newacronym{sev}{SEV}{standard event}
\newacronym{nps}{NPS}{noise power spectral density}
\newacronym{of}{OF}{optimum filter}
\newacronym{gof}{GOF}{generalized optimum filter}
\newacronym{roc}{ROC}{receiver operating characteristic}

\newacronym{ml}{ML}{maximum likelihood}
\newacronym{snr}{SNR}{signal-to-noise ratio}
\newacronym{llr}{LLR}{log-likelihood ratio}
\newacronym{glrt}{GLRT}{generalized likelihood ratio test}
\newacronym{dft}{DFT}{discrete Fourier transform}
\newacronym{fft}{FFT}{fast Fourier transform}
\newacronym{rfft}{RFFT}{real fast Fourier transform}
\newacronym{fwhm}{FWHM}{full width at half maximum}

\newacronym{lngs}{LNGS}{Laboratori Nazionali del Gran Sasso}

\newacronym{Si}{Si}{silicon}
\newacronym{NaI}{NaI}{sodium iodide}

\begin{document}

\newcommand{\affi}{\affiliation{Max-Planck-Institut f\"ur Physik, 85748 Garching - Germany}}
\newcommand{\affii}{\affiliation{INFN - Sezione di Roma, 00185 Roma - Italy}}
\newcommand{\affiii}{\affiliation{Gran Sasso Science Institute, 67100 L'Aquila - Italy}}
\newcommand{\affiv}{\affiliation{INFN - Laboratori Nazionali del Gran Sasso, 67100 Assergi - Italy}}
\newcommand{\affv}{\affiliation{Marietta-Blau-Institut f\"ur Teilchenphysik, 1010 Wien - Austria}}
\newcommand{\affvi}{\affiliation{Dipartimento di Scienze Fisiche e Chimiche, Università degli Studi dell' Aquila, 67100 L'Aquila - Italy}}
\newcommand{\affvii}{\affiliation{Atominstitut, Technische Universit\"at Wien, 1020 Wien - Austria}}
\newcommand{\affviii}{\affiliation{State Key Laboratory of Functional Crystals and Devices, Shanghai Institute of Ceramics, Chinese Academy of Sciences, 201899 Shanghai - China}}
\newcommand{\affix}{\affiliation{Helsinki Institute of Physics, 00014 University of Helsinki - Finland}}
\newcommand{\affx}{\affiliation{SNOLAB, P3Y 1N2 Lively - Canada}}
\newcommand{\affxi}{\affiliation{CNR-SPIN c/o Dipartimento di Scienze Fisiche e Chimiche, Università degli Studi dell’Aquila, 67100 L’Aquila - Italy}}
\newcommand{\affxii}{\affiliation{Present address: Department of Physics, ETH Zurich, CH-8093 Zurich, Switzerland}}
\newcommand{\affxiii}{\affiliation{Present address: ETH Zurich - PSI Quantum Computing Hub, Paul Scherrer Institute,CH-5232 Villigen, Switzerland}}
\newcommand{\affCNR}{\affiliation{Consiglio Nazionale delle Ricerche, Istituto di Nanotecnologia, 00185 Roma - Italy}}
\newcommand{\afftum}{\affiliation{Technische Universität München, 80333 München - Germany}}

\newcommand{\corr}{\email{Corresponding author: philipp.schreiner@tuwien.ac.at}}

\author{G.~Angloher}\affi
\author{M.~R.~Bharadwaj}\affi
\author{A.~B\"ohmer}\affv\affvii
\author{S.~Braun}\affv\affvii
\author{M.~Cababie}\affv\affvii
\author{I.~Colantoni}\affCNR\affii
\author{I.~Dafinei}\affii\affiii
\author{N.~Di~Marco}\affiii\affiv
\author{C.~Dittmar}\affi
\author{F.~Ferella}\affiv
\author{F.~Ferroni}\affii\affiii
\author{S.~Fichtinger}\affv
\author{A.~Filipponi}\affiv\affvi
\author{M.~Friedl}\affv
\author{D.~Fuchs}\affv\affvii
\author{L.~Gai}\affviii
\author{M.~Gapp}\affi
\author{M.~Heikinheimo}\affix
\author{K.~Heim}\affi\afftum
\author{K.~Huitu}\affix
\author{M.~Kellermann}\affv\affvii
\author{L.~Pagnanini}\affiii\affiv
\author{S.~Pirro}\affiv
\author{F.~Pr\"obst}\affi
\author{G.~Profeta}\affiv\affvi
\author{A.~Puiu}\affiv
\author{F.~Reindl}\affv\affvii
\author{K.~Sch\"affner}\affi\afftum
\author{J.~Schieck}\affv\affvii
\author{P.~Schreiner}\corr\affv\affvii
\author{C.~Schwertner}\affv\affvii
\author{K.~Shera}\affi
\author{M.~Stahlberg}\affi
\author{A.~Stendahl}\affix
\author{M.~Stukel}\affiv\affx
\author{C.~Tresca}\affiv\affxi
\author{S.~Yue}\affviii
\author{V.~Zema}\affi\affv
\author{Y.~Zhu}\affviii
\author{L.~Ziegele}\affi
\author{N.~Zimmermann}\affix

\collaboration{The COSINUS Collaboration}
\noaffiliation

\title{Generalized optimum filtering for pulse reconstruction and triggering on decaying baselines}
\date{\today}

\begin{abstract}
  The \gls{of} is a standard method for pulse triggering and amplitude reconstruction in a wide range of particle detectors. It assumes a flat baseline and therefore experiences amplitude bias, missed events, and false triggers when pulses occur on decaying tails of earlier events. We introduce a \gls{gof} that models baseline variations explicitly while retaining the already established filter and trigger pipelines. The \gls{of} is recovered as the constant baseline special case of the \gls{gof}. In a high-rate measurement of a \gls{tes} based cryogenic calorimeter, where typical pulse decay times and event rates are $\sim\SI{0.9}{\second}$ and $\sim\SI{0.4}{\per\second}$, respectively, the \gls{gof} achieves a threshold of \SI[separate-uncertainty=true]{0.94(7)}{\kilo\electronvolt}, compared to \SI[separate-uncertainty=true]{4.4(3)}{\kilo\electronvolt} with the \gls{of}. In a reanalysis of a previously published low-rate measurement, it improves the baseline resolution from \SI[separate-uncertainty=true]{441(11)}{\electronvolt} to \SI[separate-uncertainty=true]{266(3)}{\electronvolt}, and strongly reduces noise trigger contamination.
\end{abstract}

\maketitle
\glsresetall

\section{Introduction}
\label{sec:intro}
Cryogenic calorimeters based on \glspl{tes} are a well established tool to study recoil energies of particles interacting with an absorber crystal in the \SI{}{\electronvolt}-\SI{}{\kilo\electronvolt} range. Typical areas of research include \gls{dm} direct detection, \gls{cevns}, and X-ray spectroscopy~\cite{Baxter2025a,Kaznacheeva2024a,Ullom2015}.
{%
\renewcommand*{\glsfirstlongdefaultfont}[1]{\emph{#1}}
The standard method for pulse triggering and pulse height reconstruction in such detectors is the \gls{of}~\cite{Gatti1986,FerreiroIachellini2019}, also called \emph{matched filter}. The \gls{of} maximizes the \gls{snr} between a pulse template that describes the expected signal shape (commonly known as standard event) and stationary, additive Gaussian noise.
}

The \gls{of} is the optimal linear filter if its assumptions hold. In particular, it assumes that the baseline is flat with statistical noise fluctuations only. This assumption fails in high rate measurements or whenever the typical pulse decay time is comparable to the average time between consecutive events. In such cases, pulses will typically sit on the exponentially decaying tails of previous pulses. In other words, even if only a single pulse \emph{maximum} is contained within a reconstruction window, the pulse can still sit on a non-flat baseline. Such situations are typical for non-low-background R\&D measurements of COSINUS~\cite{Angloher2026} \gls{NaI} detectors, where rates can be $\order{\si{\per\second}}$ and pulse decay times are $\order{\si{\second}}$. Periodically injected electric heater pulses used for monitoring and calibration/stabilization can further add to the rate.

Such decaying baselines affect both amplitude reconstruction and pulse triggering. The \gls{of} amplitude acquires a bias whose sign and magnitude depend on the noise-weighted overlap between the pulse template and the baseline. A negative bias can shift small pulses below threshold, whereas a positive bias can push the filter output above threshold, causing repeated false triggers.

  {%
    \renewcommand*{\glsfirstlongdefaultfont}[1]{\emph{#1}}
    Possible ad hoc mitigations of this problem include deliberate suppression of low-frequency filter components and the removal of contaminated events with dedicated quality cuts. However, these approaches do not explicitly target the origin of the reconstruction bias. Here, we incorporate an explicit baseline description directly into the filter model and derive a \gls{gof}. The method trades some of the \gls{of}'s ideal resolution on perfectly flat baselines for reconstruction fidelity and trigger purity in the presence of decaying baselines.

    The formalism presented here is closely related to established but often differently used methods in other fields, namely the \gls{glrt} in statistical literature (see~\cite{Kay1998} for an introduction), and the \emph{generalized} $\mathcal{F}$-\emph{statistic} in the gravitational waves community~\cite{Jaranowski1998, Cutler2005, Prix2007, Jaranowski2012}. Related approaches have also been studied for \gls{tes}-based X-ray spectroscopy and rare event searches under the names \emph{matrix optimum filter} and \emph{constrained filter}~\cite{Alpert2013, Fowler2015, Borghesi2022}, primarily to mitigate dead time in high event rate measurements. Their considerations were (intentionally) limited to the time domain, which required dedicated software. In this work, we formulate it as a generalization of the ``standard'' \gls{of} and show that it can be implemented within the usual Fourier domain filtering and triggering framework without additional computational cost.
  }

This paper is structured as follows: \cref{sec:of} summarizes the standard \gls{of} and its limitations on non-flat baselines. \cref{sec:gof-generalization} introduces the \gls{gof} and its relation to the \gls{of}. Sections \cref{sec:gof-aboveground} and \cref{sec:gof-underground} demonstrate the method on high- and low-rate \gls{NaI} data, respectively. Finally, our findings are summarized in \cref{sec:conclusion}.

\section{The optimum filter and its limitations}
\label{sec:of}
The \gls{of} is commonly introduced as the linear filter that maximizes the \gls{snr} between a known pulse template and noise characterized by its \gls{nps}~\cite{Gatti1986}. In this formulation, frequency components are weighted according to their expected signal content relative to the noise, such that frequency ranges with high noise contribute less to the reconstructed pulse amplitude.

Although the \gls{snr} perspective provides an intuitive motivation for the \gls{of}, we first reformulate the filter problem in terms of likelihood functions, which is more convenient for the filter generalization presented in this work.

\subsection{Statistical description}
The standard \gls{of} is based on the linear model
\begin{equation}
  \label{eq:gof-model_of}
  \vq d = A\vq\sev + \vq n,
\end{equation}
describing a detector signal $\vq d$ as the superposition of a signal template $\vq\sev$ with amplitude $A$ and (not necessarily white) Gaussian noise $\vq n$ with covariance matrix $\mq\nc$. In its real \gls{dft} representation $\rfftq{\vq n}$, the noise is assumed to be independently Gaussian distributed with mean zero and variance
\begin{equation}
  \label{eq:gof-nps_in_terms_of_variance}
  \Var{\rfftq{n}_k} = \EV{|\rfftq n_k|^2} = \frac{N}{2\Delta t}\nps(f_k),
\end{equation}
where $\nps$ is the one-sided \gls{nps} and $\Delta t$ is the sample length of the digitized data. Vector quantities, $\vq x$, are real-valued with length $N$ (which we chose to be an integer power of two for numerical efficiency), and their \gls{dft} counterparts, $\rfftq{\vq x}$, have length $N/2 + 1$. Components of those vectors are denoted $x_i$ and $\rfftq{x}_k$, respectively. This work uses the same \gls{dft} convention as \numpy{} (not unitary).

Since $\vq d - A\vq\sev = \vq n$ follows a multivariate Gaussian distribution with covariance $\mq\nc$, the likelihood function of the model given the data $\vq d$ reads
\begin{equation*}
  \label{eq:gof-likelihood_of}
  \lh(\vq d|A) \propto\exp[-\frac{1}{2}\iprodEucl{\qty(\vq d-A\vq\sev)}{\mq\nc\inv\qty(\vq d-A\vq\sev)}].
\end{equation*}
After introducing the two (equivalent) noise-weighted inner products
\begin{equation*}
  \label{def:gof-inner_products}
  \iprod{\vq x}{\vq y} \mdef \iprodEucl{\vq x}{\mq\nc\inv\vq y},\quad \iprodF{\rfftq{\vq x}}{\rfftq{\vq y}} \mdef \frac{2\Delta t}{N}\sum_{k=0}^{N/2}\kappa_k \frac{\real[\rfftq x^*_k\rfftq y_k]}{\nps(f_k)},\quad \kappa_k = \left\{
  \begin{array}{l}
    1,\quad k=0,\,N/2 \\ 2,\quad \text{else}
  \end{array}
  \right.,
\end{equation*}
we can express the log-likelihood $\llh(\vq d|A) \mdef \ln\lh(\vq d|A)$ as
\begin{equation}
  \label{eq:log-likelihood}
  \llh(\vq d|A) = -\frac{1}{2}\iprodF{\rfftq{\vq d}}{\rfftq{\vq d}} + A\iprodF{\rfftq{\vq d}}{\rfftq{\vq\sev}} - \frac{A^2}{2}\iprodF{\rfftq{\vq\sev}}{\rfftq{\vq\sev}} + \mathrm{const}.
\end{equation}
Setting its derivative with respect to $A$ to zero yields the \gls{ml} estimator of the true pulse amplitude $\ofph$, and its variance is given by the inverse Fisher information matrix
\begin{equation}
  \label{eq:gof-ml_amplitude_of}
  \ofph = \frac{\iprodF{\rfftq{\vq d}}{\rfftq{\vq \sev}}}{\iprodF{\rfftq{\vq \sev}}{\rfftq{\vq \sev}}},\quad\Varnors{\ofph} = \Signors{\ofph}^2 = \frac{1}{\iprodF{\rfftq{\vq\sev}}{\rfftq{\vq\sev}}}.
\end{equation}
Asymptotically, $\ofph$ is normally distributed with mean $A$ (the true amplitude) and standard deviation $\Signors{\ofph}$~\cite{Wald1943}. In the cryogenic calorimeter community, $\ofph$ and $\Signors{\ofph}$ are known as the \emph{optimum filter amplitude} and \emph{baseline resolution}. Notably, this value for $\Signors{\ofph}$ can be used as a sanity check for the baseline resolution found empirically.

The estimator $\ofph$ can be implemented as a filter kernel applied to continuous stream data, either through cross-correlation in the time domain with
\begin{equation*}
  \label{eq:gof-filter_kernel_tdom}
  h'_j\mdef\frac{\qty(\iprodEucl{\vq\sev}{\mq\nc\inv})_j}{\iprod{\vq\sev}{\vq\sev}},
\end{equation*}
or through \gls{fft} convolution with
\begin{equation}
  \label{eq:gof-filter_kernel_fdom}
  \rfftq{h}_k\mdef\frac{2\Delta t}{\iprodF{\rfftq{\vq{\sev}}}{\rfftq{\vq{\sev}}}}\frac{\rfftq\sev_k^*}{\nps(f_k)}.
\end{equation}
The latter is usually preferred as it permits usage of efficient algorithms like the \emph{overlap-add-method}~\cite{Press2007}.
In typical implementations, the constant component of the kernel, $\rfftq h_0$, is set to zero~\cite{Doriese2009}, thereby removing a constant voltage offset from the data. As shown in \cref{sec:gof-relation_to_of}, this conventional removal corresponds to the degree-zero special case of the generalized filter.

\subsection{Pulse shape discrimination from filter amplitudes}
\label{sec:psd}
The likelihood interpretation of the \gls{of} amplitude provides a natural pulse shape discriminator. For two templates, $\vq\sev_1$ and $\vq\sev_2$, the difference between their maximized log-likelihoods can be evaluated solely from the reconstructed amplitudes, $\ofph{(\vq\sev_1)}$ and $\ofph{(\vq\sev_2)}$, and their variances
\begin{equation}
  \label{def:gof-discriminator}
  D(\vq d) \mdef 2\ln\qty(\frac{\lh(\vq d|\ofph{(\vq\sev_1)}, \vq\sev_1)}{\lh(\vq d|\ofph{(\vq\sev_2)}, \vq\sev_2)}) = \frac{\ofph{(\vq\sev_1)}^2}{\Varnors{\ofph{(\vq\sev_1)}}} - \frac{\ofph{(\vq\sev_2)}^2}{\Varnors{\ofph{(\vq\sev_2)}}}.
\end{equation}
If the true filter amplitudes were known exactly, this would be the most powerful discriminator between the two template hypotheses in the Neyman--Pearson sense~\cite{Neyman1933}, provided that the two hypotheses use the same noise model, i.e.\ \gls{nps}. Since we estimate the amplitudes from $\vq d$ itself, however, theoretical optimality -- while expected asymptotically -- is not necessarily guaranteed. Therefore, decision boundaries have to be defined based on simulation studies (cf.\ \cref{subsec:gof-aboveground_psd}). If prior template probabilities are available (e.g.\ when correlated detector channels provide additional information that favors one shape over another), they can be combined with the likelihood to form Bayesian posterior discriminators.

\subsection{Decaying baselines and reconstruction bias}
\label{sec:decaying_baselines}
The model in \cref{eq:gof-model_of} explicitly assumes zero mean noise and does not account for a deterministic, non-flat baseline contribution $\vq\bl$. If the data instead contains
\begin{equation*}
  \label{eq:gof-model_of_with_bl}
  \vq d = A\vq\sev + \vq\bl + \vq n,
\end{equation*}
the reconstructed \gls{of} amplitude becomes biased by
\begin{align*}
  \Delta \ofph \mdef \EV[]{\frac{\iprodF{A\rfftq{\vq\sev} + \rfftq{\vq\bl} + \rfftq{\vq n}}{\rfftq{\vq\sev}}}{\iprodF{\rfftq{\vq\sev}}{\rfftq{\vq\sev}}}} - A = \frac{\iprodF{\rfftq{\vq\bl}}{\rfftq{\vq\sev}}}{\iprodF{\rfftq{\vq\sev}}{\rfftq{\vq\sev}}},
\end{align*}
whenever the baseline components have a non-zero overlap with the template (in a noise-weighted sense). For an exponentially decaying baseline with decay constant $\tau$,
\begin{align*}
  \bl(t) = \Pamp\e^{-(t + t')/\tau},
\end{align*}
the bias depends both on the amplitude $\Pamp$ of the preceding pulse tail and the time $t'$ since that pulse occurred,
\begin{equation}
  \label{eq:gof-bias}
  \begin{aligned}
    \Delta\ofph(\Pamp,t') = \Pamp\e^{-\frac{t'}{\Pdecay}}\biasScale,\quad\biasScale \mdef \frac{\iprod{e^{-\vq{t}/\Pdecay}}{\vq\sev}}{\iprodF{\rfftq{\vq\sev}}{\rfftq{\vq\sev}}}.
  \end{aligned}
\end{equation}
The overlap factor $\biasScale$ can have either sign, depending on the template and the \gls{nps}, and directly determines the sign and overall scale of the bias. Any $\biasScale\neq 0$ is undesirable as it compromises the amplitude reconstruction. For triggering specifically, a negative bias can shift low-amplitude pulses below threshold, while a positive bias can keep the filter output above threshold on a decaying tail, causing false triggers.

Since both the amplitudes of preceding pulses and their temporal separations are stochastic, the reconstruction bias is itself random and therefore broadens the amplitude distribution beyond the intrinsic \gls{of} resolution.

Assuming independently distributed pulse amplitudes and exponentially distributed inter-arrival times with event rate $\Prate$, the expected bias scales as
\begin{equation}
  \label{eq:gof-bias_expecation_value}
  \EVnors{\Delta\ofph} = \frac{\biasScale\,\EV \Pamp}{1+\frac{1}{\Prate\Pdecay}},
\end{equation}
which goes to zero for low event rates ($\Prate\rightarrow 0$) and/or fast decay times ($\Pdecay\rightarrow 0$). For $\Pdecay\rightarrow \infty$, i.e.\ step-like pulses, the expected bias also vanishes, because the exponential approaches a constant and $\biasScale\propto\iprod{\vq 1}{\vq\sev} = 0$ (cf.\ \cref{sec:gof-relation_to_of}).

\begin{figure*}
  \centering
  \includegraphics[width=\linewidth]{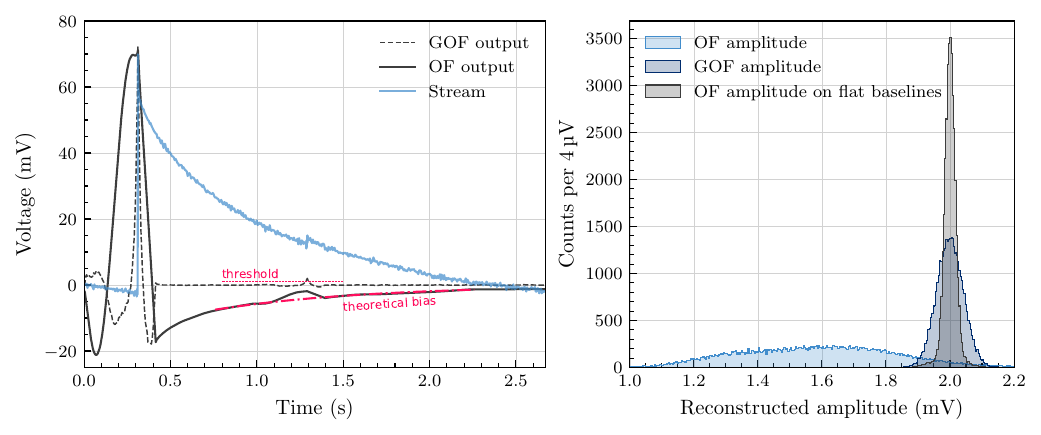}
  \caption{Illustration of decaying baseline bias. \figleft A high energy pulse (blue) exhibits a long decaying tail that biases the \gls{of} output (solid gray) for several seconds. The calculated bias, \cref{eq:gof-bias}, is shown as a dash-dotted magenta line. Consequently, the small pulse at \SI{1.3}{\second} is missed by the trigger because its \gls{of} output does not exceed the threshold. The \gls{gof} output (dashed gray) correctly triggers the small pulse. \figright Reconstructed amplitudes of simulated \SI{2}{\milli\volt} pulses. With the \gls{of}, pulses placed on decaying baselines are strongly biased towards lower amplitudes (light blue), while the \gls{gof} reconstruction (dark blue) remains unbiased. This comes at the cost of not reaching the ideal \gls{of} resolution as demonstrated with artificially flattened baselines and the gray histogram.}
  \label{fig:gof-bias_demo}
\end{figure*}
\cref{fig:gof-bias_demo} illustrates the time-dependent reconstruction bias of the \gls{of} for a pulse occurring on a decaying baseline. In the left panel, the long tail of a high energy pulse (blue) biases the \gls{of} output (solid gray) below zero for several seconds. The bias follows the exponential scaling derived in \cref{eq:gof-bias} and prevents the small pulse at \SI{1.3}{\second} from crossing the trigger threshold. The \gls{gof} output (dashed gray), by contrast, remains approximately unbiased because the tail is included in the model as a non-flat baseline contribution.

The right panel demonstrates the corresponding effect on amplitude reconstruction. Simulated \SI{2}{\milli\volt} pulses on decaying baselines exhibit a broadened distribution shifted towards smaller amplitudes when reconstructed with the \gls{of} (light blue). For this dataset, we find $\biasScale\sim-0.2$, $\EV \Pamp \sim \SI{9}{\milli\volt}$, $R\sim\SI{0.4}{\per\second}$, and $\tau\sim\SI{0.9}{\second}$, yielding an expected bias of about \SI{-0.5}{\milli\volt} according to \cref{eq:gof-bias_expecation_value}, which is in good agreement with the empirical result. By contrast, the reconstruction on artificially flattened baselines, i.e.\ baselines from which we subtracted a cubic polynomial fit before simulating pulses, is sharp and unbiased (gray). The \gls{gof} yields an unbiased reconstruction also on decaying baselines (dark blue), although the \gls{of} remains superior in resolution under genuinely flat baseline conditions.

\section{Filter generalization}
\label{sec:gof-generalization}
The problem of the \gls{of} in the above discussion is that non-flat baselines are not accounted for. The extension of \cref{eq:gof-model_of} which explicitly models the baseline reads
\begin{equation}
  \label{eq:gof-model_gof}
  \vq d = A\vq\sev + \mq{B}\vq{a} + \vq n,
\end{equation}
where $\mq{B}=[\vq{\bl}\nth{0}, ..., \vq{\bl}\nth{k}]$ is an $(N\times (k+1))$-matrix that collects $k+1$ baseline basis functions as column vectors, and $\vq{a}$ is the corresponding coefficient vector.

Although the following construction applies to any linear basis, we use degree-$k$ polynomials in this work. While an exponential basis would be more directly motivated by pulse tails, realistic pileup can involve multiple pulse shapes (e.g.\ from events originating in different parts of the detector, or artificially injected heater pulses) and unknown decay constants. We therefore use low-degree polynomials, which provide a locally flexible, data-independent approximation.

The log-likelihood for the extended model (without the irrelevant constant term) reads
\begin{equation*}
  \label{eq:gof-llh}
  \begin{aligned}
    \llh(\vq d|A,\vq a) &= -\frac{1}{2}\iprodF{\rfftq{\vq d}}{\rfftq{\vq d}} - \frac{1}{2}\iprodEucl{\vq{\xi}}{\mq\Gamma\vq{\xi}} + \iprodEucl{\vq{j}}{\vq{\xi}},
  \end{aligned}
\end{equation*}
where we introduced the shorthand notations
\begin{align*}
  \vq{\xi}\mdef \mqty(A \\ \vq{a}),\quad\vq{j}\mdef\mqty(\iprodF{\rfftq{\vq d}}{\rfftq{\vq\sev}} \\ \vq{\projdat}),\quad \mq\Gamma \mdef \mqty(
  \iprodF{\rfftq{\vq\sev}}{\rfftq{\vq\sev}} & \vq{\projsev}\transp \\
  \vq{\projsev} & \mq{\gm}
  ),
\end{align*}
in terms of the projection coefficient vectors $\vq{\projdat}$ and $\vq{\projsev}$, as well as the \emph{Gram matrix} $\mq{\gm}$, defined by
\begin{align*}
  \projdat_j \mdef \iprodF{\rfftq{\vq\bl}\nth{j}}{\rfftq{\vq d}},\quad \projsev_j \mdef \iprodF{\rfftq{\vq\bl}\nth{j}}{\rfftq{\vq\sev}},\quad \gm_{jl} \mdef \iprodF{\rfftq{\vq\bl}\nth{j}}{\rfftq{\vq\bl}\nth{l}}.
\end{align*}
From this representation, we can read off the \gls{ml} estimators $(\gofph~ \hat{\vq{a}})\transp = \hat{\vq{\xi}} = \mq{\Gamma}\inv\vq{j}$, as well as the Fisher information matrix $\mq\Gamma$, and hence $\Varnors\gofph=(\mq\Gamma\inv)_{AA}$. Exploiting the block structure~\cite{Lu2002} of $\mq\Gamma$ allows us to explicitly invert it and arrive at
\begin{equation}
  \label{eq:gof-ml_amplitude_gof}
  \gofph = \frac{\iprodF{\rfftq{\vq\sev}}{\rfftq{\vq d}} - \iprodEucl{\vq{\projsev}}{\mq{\gm}\inv\vq{\projdat}}}{\iprodF{\rfftq{\vq\sev}}{\rfftq{\vq\sev}} - \iprodEucl{\vq{\projsev}}{\mq{\gm}\inv\vq{\projsev}}},\quad \hat{\vq{a}}(A) = \mq{\gm}\inv\qty(\vq{\projdat} - A\vq{\projsev}),\quad \Varnors\gofph = \frac{1}{\iprodF{\rfftq{\vq\sev}}{\rfftq{\vq\sev}} - \iprodEucl{\vq{\projsev}}{\mq{\gm}\inv\vq{\projsev}}}.
\end{equation}
It is useful to define the template component that is orthogonal to the baseline subspace $\vq\sev_{\perp}\mdef\vq\sev-\mq{B}\mq{\gm}\inv\vq{\projsev}$. With that, the \gls{gof} amplitude and its variance simplify to
\begin{equation}
  \label{eq:gof-ml_amplitude_gof_simplified}
  \gofph = \frac{\iprodF{\rfftq{\vq\sev}_{\perp}}{\rfftq{\vq d}}}{\iprodF{\rfftq{\vq\sev}_{\perp}}{\rfftq{\vq\sev}}},\quad \Varnors\gofph = \frac{1}{\iprodF{\rfftq{\vq\sev}_{\perp}}{\rfftq{\vq\sev}}} \ge \frac{1}{\iprodF{\rfftq{\vq\sev}}{\rfftq{\vq\sev}}} = \Varnors{\ofph}.
\end{equation}
The generalized estimator therefore has the same form as the standard \gls{of} estimator, \cref{eq:gof-ml_amplitude_of}, except that the original template, $\vq\sev$, is replaced by its component orthogonal to the chosen baseline model, $\vq\sev_{\perp}$.

An important observation is that, relative to the \gls{of} on flat baselines, the \gls{gof} generally acquires an intrinsic resolution penalty because template components that overlap with the baseline model are no longer available for amplitude estimation.

Finally, note that if the template and baseline basis in \cref{eq:gof-model_gof} are not treated separately but instead combined as columns of a single design matrix $\mq{M}\equiv(\vq\sev, \mq{B})$, the filter can be interpreted as a generalized least squares problem whose solution is the previously found \gls{ml} estimator
\begin{equation*}
  \hat{\vq{\xi}} = \mq{\Gamma}\inv\vq{j} = \qty(\mq{M}\transp\mq\nc\inv\mq{M})\inv\,\mq{M}\transp\mq\nc\inv\vq{d}.
\end{equation*}
Consequently, the \gls{gof} can be understood as incorporating the noise model into an ordinary least squares fit of a scaled template and baseline, the solution of which would otherwise take the form $(\mq{M}\transp\,\mq{M})\inv\,\mq{M}\transp\vq{d}$.

\subsection{Relation to the optimum filter}
\label{sec:gof-relation_to_of}
The generalized amplitude estimator and its variance, given in \cref{eq:gof-ml_amplitude_gof_simplified}, have the same form as their standard \gls{of} counterparts in \cref{eq:gof-ml_amplitude_of}. The difference is that the \gls{gof} does not use the full template, but only the component that is orthogonal to the chosen baseline basis, making it equivalent to a standard \gls{of} constructed from $\vq\sev_{\perp}$ rather than $\vq\sev$.

Consequently, the \gls{gof} kernel is obtained from \cref{eq:gof-filter_kernel_fdom} by replacing the template with its baseline-orthogonal component:
\begin{equation*}
  \label{eq:gof-filter_kernel_fdom_gof}
  \rfftq h_k = \frac{2\Delta t}{\iprodF{\rfftq{\vq\sev}_{\perp}}{\rfftq{\vq\sev}}}\frac{(\rfftq{\vq\sev}_{\perp})^*_k}{\nps(f_k)}.
\end{equation*}
The \gls{gof} can therefore be evaluated and applied in the same frequency-domain filtering and triggering framework as the standard \gls{of}.

If the baseline model only contains a constant offset, $\mq{B} = \vq 1$, the projection of the template onto the baseline subspace is the constant component of the template, which corresponds to the zero-frequency component in Fourier space. Therefore,
\begin{align*}
  \rfftq{\vq\sev}_{\perp} = \qty[0,\rfftq{\sev}_1,\ldots,\rfftq{\sev}_{N/2}],
\end{align*}
or, equivalently, $\vq\sev_{\perp}$ is the mean-subtracted template. Hence, imposing $\rfftq h_0 = 0$ is equivalent to including a constant baseline term in the model. The standard \gls{of} is therefore the degree-zero special case of the \gls{gof}.

Finally, the definition for the pulse shape discriminator, \cref{def:gof-discriminator}, also carries over after the replacement $\ofph \rightarrow \gofph$, because after profiling out the baseline coefficients by inserting their \gls{ml} estimator into the log-likelihood, $\llh(\vq d|A, \hat{\vq a}(A))$, the resulting expression is structurally identical to \cref{eq:log-likelihood}.

\subsection{Practical filter construction and consistency requirement}
The \gls{nps} is estimated by averaging the spectra of a large number of randomly chosen baselines that were cleaned from pulses and artifacts. Before Fourier transformation, each trace is detrended with respect to the selected baseline model and multiplied by a window function~\cite{Press2007}. The normalization used throughout this work is given in \cref{eq:gof-nps_in_terms_of_variance}.

Importantly, the detrending procedure must be consistent with the baseline basis included in the filter model. \Cref{eq:gof-model_gof} separates deterministic baseline components from stochastic noise. Consequently, baseline variations that can be described by the chosen basis must be removed from the noise records before estimating the \gls{nps}. For example, a cubic polynomial baseline subtraction has to be performed if the \gls{nps} is intended to be used for a cubic polynomial \gls{gof}. Likewise, only a constant offset must be subtracted for the \gls{of}.
Using mismatched polynomial degrees can violate the variance relation derived above, \cref{eq:gof-ml_amplitude_gof}, even if the resulting filter response appears qualitatively reasonable.

The pulse template is obtained by averaging a cleaned set of pulses. It is recommended (and used throughout this work) to remove residual noise in the signal description by subsequently fitting the averaged pulse with a suitable pulse shape model~\cite{Pr_bst1995,Angloher2026a}, and to use the fitted model as the template for filter creation.

\subsection{Bias vs. resolution}
The \gls{gof} trades filter resolution for reconstruction fidelity in the presence of non-flat baselines. By construction, it projects out those components of the signal template that can be described by the chosen baseline model. Consequently, it has less signal information available than the standard \gls{of} and therefore a broadened intrinsic resolution on flat baselines, as reflected by \cref{eq:gof-ml_amplitude_gof_simplified}. Hence, the \gls{of} should be preferred unless its reconstruction errors on non-flat baselines outweigh the resolution gain.

A simple criterion for distinguishing these regimes is to compare the expected \gls{of} bias, $\EVnors{\Delta\ofph}$, with the nominal \gls{of} resolution, $\Signors{\ofph}$. If a mean bias larger than the baseline resolution is considered unacceptable, the \gls{gof} is indicated when
\begin{equation}
  \label{eq:gof-gias_resolution_tradeoff}
  \left|\EVnors{\Delta\ofph}\right| \stackrel{\eqref{eq:gof-bias_expecation_value}}{=} \frac{|\biasScale(\Pdecay)|\,\EV \Pamp}{1+\frac{1}{\Prate\Pdecay}} > \frac{1}{\sqrt{\iprodF{\rfftq{\vq\sev}}{\rfftq{\vq\sev}}}} \stackrel{\eqref{eq:gof-ml_amplitude_of}}{=} \Signors{\ofph}.
\end{equation}
Conversely, if the expected bias is small compared to $\Signors{\ofph}$, the \gls{of} may be used for its better resolution. This criterion is particularly useful for rough projections and for building intuition about how the tradeoff scales with the dimensionless product $\Prate\Pdecay$.

The comparison in \cref{eq:gof-gias_resolution_tradeoff} should, however, be understood as a practical rule of thumb rather than a universal decision criterion. The bias distribution is typically asymmetric (cf.\ \cref{fig:gof-bias_demo}), such that its mean alone does not characterize it well. In reality, the tradeoff depends on
\begin{enumerate}
  \item the noise-weighted norm of the template, $\iprodF{\rfftq{\vq\sev}}{\rfftq{\vq\sev}}$, which determines the nominal \gls{of} variance and which not only depends on the physical pulse shape and noise but also on the sample length of the data acquisition, $\Delta t$, and the chosen reconstruction window size, $N$, because they dictate the resolvable frequencies,
  \item the overlap of the template with the baseline basis, $\vq{\projsev}\transp\mq{\gm}\inv\vq{\projsev}$, determining the \gls{gof} resolution penalty, which is connected to
  \item the pulse shape, since smoother templates can be better absorbed by polynomial baseline components than fast templates,
  \item the event rate relative to the pulse decay time, $\Prate\Pdecay$,
  \item the amplitude spectrum, i.e.\ the distribution of $\Pamp$.
\end{enumerate}
There is therefore no universal polynomial degree, nor a universal transition point between \gls{of} and \gls{gof} usage. For a fixed combination of template, \gls{nps}, baseline model, event rate, and amplitude spectrum, the effective \gls{of} performance can, however, be evaluated numerically and compared directly to the \gls{gof} variance. The selection of the appropriate baseline model can then be framed as an optimization problem, where the goal is to choose the lowest complexity model that sufficiently suppresses reconstruction bias without causing an unnecessary loss of resolution.

\begin{figure}
  \centering
  \includegraphics[width=0.5\linewidth]{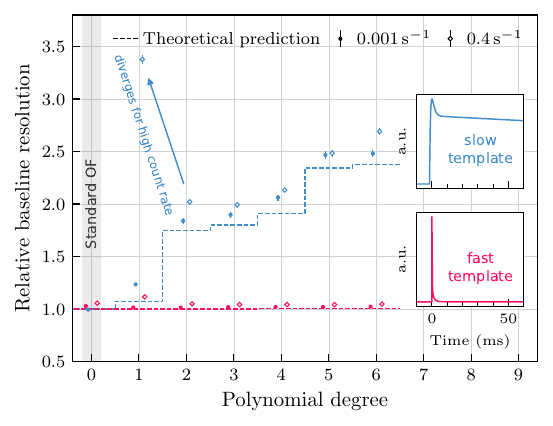}
  \caption{Scaling of the \gls{gof}'s resolution with polynomial degree. The theoretical resolutions as calculated in \cref{eq:gof-ml_amplitude_gof_simplified} (dashed steps) are overlaid with the empirically obtained resolutions for both a high event rate (diamond) and low event rate (circle) scenario. The colors correspond to the two different template shapes on the right. All resolution values are given relative to the theoretical \gls{of} resolution (i.e.\ degree-zero \gls{gof}) of the respective template's filter in the low rate limit.}
  \label{fig:resolution_scaling}
\end{figure}

For illustration, we simulate pulse streams mimicking the experimental situation described later in \cref{sec:gof-aboveground}. The simulated streams contain pulses with the ``slow template'' shape (cf.\ inset of \cref{fig:resolution_scaling}) and amplitudes between 0 and \SI{240}{\milli\volt} at low and high event rates. We then randomly superimpose 3000 single pulses with a fixed amplitude of \SI{5}{\milli\volt} for both the ``slow'' and ``fast'' shape and reconstruct their amplitudes using \glspl{gof} of different polynomial degrees. The required \glspl{nps} are constructed from empty noise traces after subtracting polynomials of the respective degree. For each filter and template, the empirical baseline resolution is determined as the standard deviation of the reconstructed amplitude distribution and compared with the prediction from \cref{eq:gof-ml_amplitude_gof_simplified}.

\Cref{fig:resolution_scaling} shows the resulting baseline resolutions for event rates of \SI{0.001}{\per\second} and \SI{0.4}{\per\second}. All values are normalized to the theoretical resolution of the degree-zero filter in the low-rate limit, i.e.\ the standard \gls{of} performance on flat baselines. As expected from \cref{eq:gof-ml_amplitude_gof_simplified}, the nominal resolution deteriorates with increasing polynomial degree because increasingly large components of the pulse template are absorbed by the baseline model. The magnitude of this effect depends on the pulse shape: fast pulses, which are poorly described by low-order polynomials, retain a nearly constant resolution, whereas smoother pulse shapes exhibit a larger penalty.

At low rate, where most pulses are reconstructed on approximately flat baselines, the empirical resolutions are slightly worse than the theoretical prediction but their trends agree. At high rate, however, the reconstructed amplitudes of the slowly decaying pulse shape strongly deviate from the flat-baseline expectation. In this regime, the standard \gls{of} and low-degree \glspl{gof} do not achieve their nominal resolutions. Increasing the polynomial degree to $\geq 3$ restores reconstruction fidelity, although at the cost of the intrinsic variance penalty discussed above. Thus, the simulation illustrates that the appropriate baseline model complexity is determined not by nominal resolution alone, but by the competition between this penalty and the baseline induced bias present in the data. In this example and for the analyses discussed in the following, a cubic baseline (degree-three) \gls{gof} is an appropriate choice.

\section{Experimental validation on high-rate data}
\label{sec:gof-aboveground}
We validate the \gls{gof} performance on R\&D data recorded in the COSINUS cryostat at the Max Planck Institute for Physics in Garching, Germany. A \SI{1}{\cm\tothe{3}} \gls{NaI} crystal (\SI{3.67}{\gram}) was mounted on a \SI{1.2}{\milli\meter} thick \gls{Si} wafer and instrumented with remoTES~\cite{Angloher2021,COSINUSCollaboration2023} readout. The \gls{NaI} pulses had a $\sim\SI{0.9}{\second}$ decay time, while the overall event rate in the \SI{62}{\hour} dataset was $\sim\SI{0.4}{\per\second}$. \Cref{fig:gof-bias_demo} shows example data for this detector and a close-up of the \gls{NaI} pulse shape is depicted in \cref{fig:aboveground}. An \iron{} X-ray source mounted next to the \gls{NaI} crystal is used for energy calibration.

This section demonstrates how the likelihood filter formulation laid out in \cref{sec:of} can be exploited for objective event selection, and how the \gls{gof}'s improved baseline robustness significantly enhances trigger performance and reconstruction fidelity in the present dataset.

\subsection{Pulse shape discrimination}
\label{subsec:gof-aboveground_psd}
\begin{figure*}
  \centering
  \includegraphics[width=\linewidth]{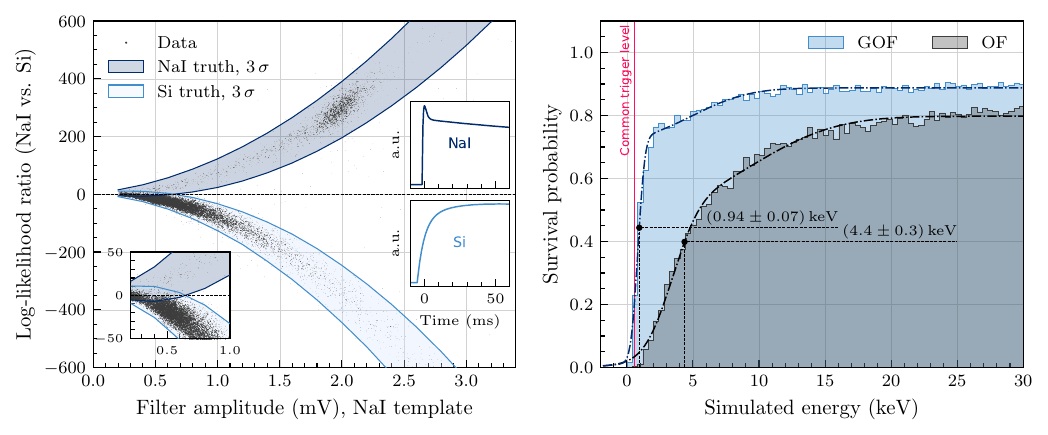}
  \caption{Results of the high-rate measurement. \figleft Likelihood-ratio based pulse shape discrimination between \gls{NaI} and \gls{Si} pulses, as obtained from \cref{def:gof-discriminator} with $\vq\sev_1$ and $\vq\sev_2$ being the \gls{NaI} and \gls{Si} template, respectively. The accumulation of events around \SI{2}{\milli\volt} originates from the \iron{} calibration source and the one around \SI{0.5}{\milli\volt} is caused by cosmogenic muons interacting in the \gls{Si} wafer. \figright Efficiency simulation data. The \gls{gof} (blue) clearly outperforms the \gls{of} (gray) at low energies. Fits to the double error function, \cref{eq:double_err}, are shown as dash-dotted lines. The respective filter thresholds, defined as the energy for which the efficiency reaches \SI{50}{\percent} of its plateau value, are indicated as well.}
  \label{fig:aboveground}
\end{figure*}

With detector designs like the present one, consisting of \gls{NaI} crystal, \gls{Si} wafer, and the remoTES which itself comprises a tungsten \gls{tes}, gold parts, and a sapphire wafer, the data commonly features a large number of pulse shapes corresponding to particle interactions in different detector parts, because they are all in thermal contact. An often challenging task is to reliably separate those shapes as only one of them is typically of interest. In the present measurement in particular, we observe a very slow shape (cf.\ left panel of \cref{fig:aboveground}) which originates from cosmogenic muons depositing $\sim\SI{350}{\kilo\electronvolt}$ in the \gls{Si} wafer, whose signals eventually propagates through the \gls{NaI} and into the \gls{tes}. The corresponding amplitude spectrum has a typical Landau--Vavilov shape~\cite{PDG2024} and coincides with $\sim\SI{1.5}{\kilo\electronvolt}$ \gls{NaI} pulses. Therefore, they constitute a pollutant when studying low energy \gls{NaI} interactions.

As demonstrated in the left panel of \cref{fig:aboveground}, the two pulse shapes can be reliably separated using the pulse shape discriminator $D$ introduced in \cref{def:gof-discriminator} down to very low energies. The dark and light blue bands are obtained as the $3\,\sigma$-confidence regions of $D$ after simulating \gls{NaI} and \gls{Si} pulses for 20 different amplitudes with 10k samples each. Naturally, the discrimination power weakens as one approaches the noise floor, and the quantile knowledge can be used to perform \emph{objective} event selection (e.g., if one is interested in \gls{NaI} events only, one can choose to select events within the \gls{NaI} $3\,\sigma$-region and reject events that simultaneously fall into the \gls{Si} $3\,\sigma$-region to reduce the risk of falsely tagging them as valid \gls{NaI} pulses), which demonstrates the benefit of formulating the filter problem in a statistical setting.

\subsection{Baseline resolution and trigger efficiency}
As a first filter performance comparison, we simulate \SI{2}{\milli\volt} pulses (the typical amplitude of \iron{} events in this measurement) on randomly selected, cleaned noise traces and reconstruct their amplitude using both the \gls{of} and cubic baseline \gls{gof}. The result is shown in \cref{fig:gof-bias_demo} (right panel). The \gls{gof} achieves an unbiased reconstruction (dark blue), i.e.\ with a mean of \SI{2}{\milli\volt}, and a baseline resolution of \SI[separate-uncertainty=true]{124.0(5)}{\electronvolt}, while the \gls{of} reconstruction is strongly biased (light blue). Since its response is asymmetric, its baseline resolution value of \SI[separate-uncertainty=true]{680(3)}{\electronvolt} has to be treated with this caveat in mind. On flat baselines (which we simulate by subtracting a cubic polynomial from them before superimposing pulses), the \gls{of} would achieve a baseline resolution of \SI[separate-uncertainty=true]{47.6(2)}{\electronvolt} (gray).

Next, we determine the trigger efficiency of \gls{of} and \gls{gof} through an end-to-end signal injection simulation. 300k scaled signal templates with uniformly distributed amplitudes are placed at random timestamps into stream chunks. Each chunk is then processed with the same filtering, triggering, and event-building chain as real data. Simulated pulses are processed one at a time to prevent artificial pileup. A notable aspect of the trigger algorithm is that smaller pulses can be ``shadowed'' by nearby larger pulses because the algorithm selects the largest filtered sample within a reconstruction window after a threshold crossing.

An injected pulse is counted as triggered if a trigger is found within a 10-sample tolerance window of its simulated timestamp. Simulated energies are binned and for each energy bin, the trigger efficiency is calculated as $N_{\mathrm{triggered}}/N_{\mathrm{simulated}}$. This procedure naturally accounts for threshold losses, shadowing effects, filter artifacts, post-trigger dead times, and dead times caused by artificially injected electric heater pulses.

\Cref{fig:aboveground} shows the results of the simulation in the right panel. For the same trigger level, the \gls{gof} achieves a much steeper rise in survival probability, which is expected in light of the bias and shuffling effects of events across the threshold described in \cref{sec:decaying_baselines}. Because of the previously mentioned trigger shadowing, here in particular by the \SI{5.9}{\kilo\electronvolt} X-rays from the \iron{} source and cosmogenic muons hitting the \gls{Si} resulting in signals around \SI{1.5}{\kilo\electronvolt}, the efficiency curve does not follow a simple sigmoid function. We therefore fit the empirical model
\begin{equation}
  \label{eq:double_err}
  \epsilon(E) = \sum_{i=1}^2 \frac{\alpha_i}{2}\qty[1+\erf\qty(\frac{E-\mu_i}{\sqrt{2}\sigma_{i}})],
\end{equation}
to extract the threshold values reported in the figure, which are defined as the simulated energy at which the survival probability reaches \SI{50}{\percent} of its plateau value. Due to non-reducible dead time caused by the periodically injected heater pulses, this plateau value never reaches one. The threshold uncertainties were bootstrapped by resampling the efficiency histogram and repeating the fit 10k times.

\section{Low-rate analysis and trigger purity}
\label{sec:gof-underground}
Following the high-rate demonstration, we reanalyze the \gls{NaI} dataset for which the first \gls{dm} exclusion limits obtained with a COSINUS prototype were reported~\cite{COSINUSCollaboration2023a}. The detector module consisted of a \SI{3.67}{\gram} \gls{NaI} crystal with remoTES phonon readout and a \gls{Si} beaker light detector, and it was operated in a low-background facility underground at \gls{lngs}, Italy. Originally, a phonon baseline resolution of \SI[separate-uncertainty=true]{441(11)}{\electronvolt} and a threshold of \SI[separate-uncertainty=true]{2.656(41)}{\kilo\electronvolt} were reported, which were obtained using the standard \gls{of}. The dataset was recorded for \SI{76}{\hour}, amounting to an exposure of \SI{11.6}{\gram\day}. The pulse decay times are again of $\order{0.1-1}\,\si{\second}$, such that a sizable amount of decaying baselines was caused by the internal \iron{} X-ray calibration source with an activity of \SI{0.11}{\becquerel} and electric heater pulses sent every \SI{20}{\second} for detector stabilization/monitoring and calibration.

To isolate the impact of the \gls{gof}'s explicit baseline modelling, we reuse the exact same pulse template and the same set of empty noise traces employed in the original analysis. The only difference is that the \gls{nps} is estimated from the noise traces after detrending them with a cubic polynomial, rather than a constant one as used for the \gls{of} in the original work. As explained previously, this consistency requirement is essential to construct the cubic baseline \gls{gof} used in the reanalysis. Finally, both the \gls{of} and \gls{gof} data are separately calibrated using the \iron{} X-ray source, thus yielding slightly different calibration factors owing to the different reconstruction methods.

\subsection{Baseline resolution and threshold performance}
\begin{figure*}
  \centering
  \includegraphics[width=\linewidth]{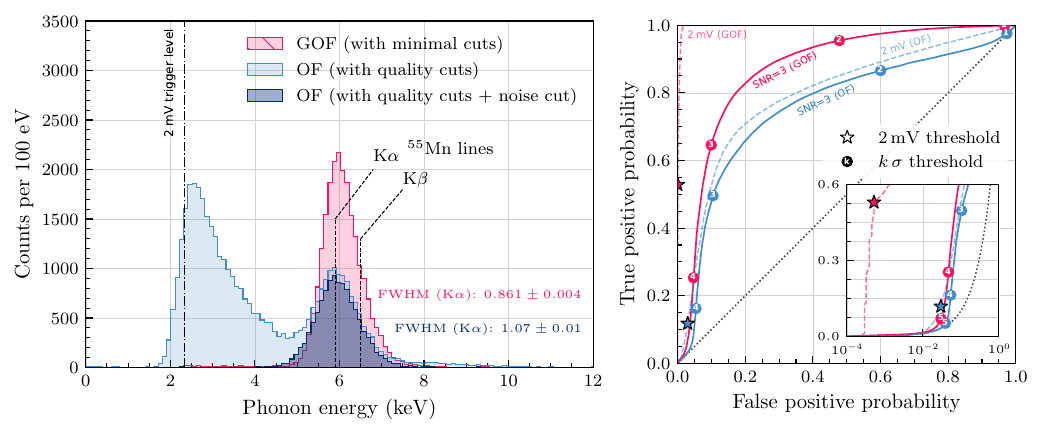}
  \caption{Results of the reanalysis of \cite{COSINUSCollaboration2023a}. \figleft The cleaned \gls{of} spectrum obtained in the original work~\cite{COSINUSCollaboration2023a} contained a sizable noise trigger population and required an additional noise cut. The light/dark blue histograms show the spectra before/after the noise cut. In this work, the spectrum consists of the $^{55}$Mn K$\alpha$ and K$\beta$ lines of the \iron{} source only -- directly after \gls{gof} triggering with minimal cuts (magenta). The \gls{fwhm} at the K$\alpha$ line is also stated for the two filters. \figright \Gls{roc} curve demonstrating the \gls{of}'s and \gls{gof}'s ability to trigger signals (true positive probability), while at the same time keeping the noise triggers (false positive probability) low. Results are shown for simulated \SI{2}{\milli\volt} pulses (dashed) and for signals with an amplitude of three times the respective filter's baseline resolution (solid). Circular markers denote thresholds in units of the corresponding baseline resolution, and stars mark the common \SI{2}{\milli\volt} trigger level.}
  \label{fig:underground}
\end{figure*}

The baseline resolutions and trigger efficiencies are determined following the procedure described in \cref{sec:gof-aboveground}. Using the \gls{gof}, we obtain a phonon baseline resolution of \SI[separate-uncertainty=true]{266(3)}{\electronvolt}, which is approximately \SI{40}{\percent} better than the previous result using the \gls{of}. At the Mn K$\alpha$ energy (\SI{5.9}{\kilo\electronvolt}), the \gls{fwhm} of the \gls{gof} is about \SI{20}{\percent} better than the one of the \gls{of} (see \cref{fig:underground}). The original work determined a trigger level of \SI{2}{\milli\volt} which (theoretically) limits to one noise trigger per \si{\kilo\gram\day}, following the prescription of~\cite{Mancuso2017}. Using the same \SI{2}{\milli\volt} trigger level, the \gls{gof}'s trigger threshold is reduced to \SI[separate-uncertainty=true]{2.33(2)}{\kilo\electronvolt}. More importantly, at one allowed noise trigger per \si{\kilo\gram\day}, the trigger level for the \gls{gof} is \SI{1.6}{\milli\volt}, which yields an even lower threshold of \SI[separate-uncertainty=true]{1.89(2)}{\kilo\electronvolt}.

These improvements demonstrate that the cubic \gls{gof} provides both a better baseline resolution and a lower usable trigger threshold. However, those two metrics alone do not fully characterize its benefits. In particular, they do not reveal the extent to which a filter trigger selects physical events rather than baseline-induced artifacts. We therefore study the purity of the triggered event set next.

\subsection{Trigger purity}
The original analysis found a large population of triggers that appeared to be noise leakage events, even though their expected number given the chosen trigger level should have been zero. A dedicated noise cut was employed to remove those events, which heavily reduced the signal survival probability (cut efficiency) at low energies. Here, we attribute these events to \emph{artifact triggers} on decaying baselines, which are distinct from randomly occurring noise fluctuations above threshold.

\Cref{fig:underground} (left panel) shows the original spectrum after quality cuts in light blue. The dedicated noise cut leaves the \iron{} line at $\sim\SI{6}{\kilo\electronvolt}$ mostly untouched (dark blue) while removing the noise/artifact leakage. In contrast, the \gls{gof} spectrum (magenta) shows no substantial residual population immediately after triggering. Only about \SI{3}{\percent} of events around 4 and \SI{8}{\kilo\electronvolt} were removed as they were clearly artifacts (unrelated to decaying baselines). After that, neither additional quality cuts nor a dedicated noise cut were required. The area difference of the \gls{of}'s and \gls{gof}'s histograms directly relates to a roughly twice as large signal survival probability at \SI{6}{\kilo\electronvolt}. The \gls{gof} therefore provides a substantially ``purer'' trigger.

\glsreset{roc}

This ``purity'' is quantified with a \gls{roc} curve: Events with amplitudes of \SI{0}{\milli\volt}, \SI{0.693}{\milli\volt} (\gls{snr}=3 for the \gls{gof}), \SI{1.041}{\milli\volt} (\gls{snr}=3 for the \gls{of}), and \SI{2}{\milli\volt} (the trigger level used in the original analysis), are simulated on randomly selected cleaned noise traces (approximately 30k for each amplitude). Each trace is processed with both filters, and the fraction of reconstructed amplitudes above each threshold in a 0--\SI{5}{\milli\volt} grid is calculated. For \SI{0}{\milli\volt} injection, this acceptance fraction is the \emph{false positive probability}, i.e.\ the noise/artifact trigger fraction. For non-zero amplitudes, it is the \emph{true positive probability} which relates to the trigger efficiency. Plotting them against each other gives the \gls{roc} curve in the right panel of \cref{fig:underground}. The numbered markers indicate thresholds in units of the respective filter's baseline resolution, while the stars mark the common \SI{2}{\milli\volt} trigger level. Zero threshold lies at the upper-right corner, where every signal and every noise fluctuation or artifact is accepted. Following the curve towards the lower left corresponds to increasing the threshold. An effective trigger approaches the upper-left corner, whereas a curve reaching the diagonal line is essentially ``guessing''~\cite{Kay1998}.

For equal-amplitude (\SI{2}{\milli\volt}) pulses, the \gls{gof} occupies the more favorable region of the \gls{roc} plane: At a given level of noise/artifact acceptance, it retains more signal events, or, equivalently, it achieves a comparable signal detection efficiency with substantially less false positives. At the \SI{2}{\milli\volt} threshold (star markers), the \gls{gof} already provides appreciable detection efficiency, whereas the \gls{of} is much more strongly affected by false positive triggers. Reaching a similar trigger efficiency with the \gls{of} would require lowering its threshold, which would further worsen its noise/artifact trigger behavior.

The comparison using signals with an amplitude of three times each filter's own baseline resolution (\gls{snr}=3) is especially informative because it factors out their inherently different baseline resolutions. Even under this normalized and therefore ``fairest'' comparison, the \gls{gof} outperforms the \gls{of} at every threshold. At sufficiently high thresholds, the \gls{of} begins to behave like a guessing trigger, while the \gls{gof} still retains some discrimination power. This particular regime is less relevant for practical triggering because the threshold exceeds the simulated signal amplitude, but it illustrates the \gls{gof}'s more favorable signal versus noise trade-off.

Together with the high-rate measurement, these results show that the \gls{gof} is useful both in strongly pileup dominated and in lower rate environments where a comparatively small population of decaying baselines can nevertheless strongly contaminate the data.

\section{Conclusion}
\label{sec:conclusion}
This work developed a generalized optimum filter for pulse reconstruction and triggering in the presence of non-flat baselines. The method extends the standard optimum filter model by including an explicit baseline description and is equivalent to filtering with the component of the pulse template orthogonal to the baseline basis. It therefore allows to reuse the standard frequency domain filter and trigger implementations while mitigating reconstruction bias from decaying pulse tails.

The \gls{gof} is not intended to replace the \gls{of} under ideal flat-baseline conditions, where the \gls{of} outperforms the \gls{gof} in terms of baseline resolution. Its advantage arises in high-rate measurements, where baseline-induced bias degrades the \gls{of}'s performance. An adaptive approach that, e.g., uses the \gls{gof} for triggering but decides between \gls{of} and \gls{gof} for amplitude reconstruction based on the local baseline slope, is also worth considering.

In a high-rate measurement of a \gls{tes}-based \gls{NaI} detector prototype, the \gls{gof} reduces the energy threshold from \SI[separate-uncertainty=true]{4.4(3)}{\kilo\electronvolt} to \SI[separate-uncertainty=true]{0.94(7)}{\kilo\electronvolt} relative to the \gls{of}. An analysis of data taken in a low-background underground facility demonstrates that decaying baseline effects remain relevant even in a lower rate measurement and can substantially degrade the purity of the standard \gls{of} trigger. In this particular case, the \gls{gof} removes the need for the dedicated noise cut required in the \gls{of} analysis and thereby provides a cleaner starting point for low energy event selection. Furthermore, the \gls{gof} achieves a baseline resolution of \SI[separate-uncertainty=true]{266(3)}{\electronvolt} and a threshold of \SI[separate-uncertainty=true]{1.89(2)}{\kilo\electronvolt}, compared to \SI[separate-uncertainty=true]{441(11)}{\electronvolt} and \SI[separate-uncertainty=true]{2.656(41)}{\kilo\electronvolt} in the original work with the standard \gls{of}.

\subsection*{Acknowledgements}
This work was supported by the Austrian Science Fund (FWF), projects \href{https://www.fwf.ac.at/en/research-radar/10.55776/PAT1239524}{10.55776/PAT1239524} (ALCDA), \href{https://www.fwf.ac.at/forschungsradar/10.55776/DFH66}{10.55776/DFH66} (Scies4Free) and \href{https://www.fwf.ac.at/forschungsradar/10.55776/I6956}{10.55776/I6956} (SFB), the Research Council of Finland (\href{https://research.fi/en/results/funding/83142}{371542}), the Klaus Tschira Foundation, and the Origins Cluster (German Research Foundation) under Germany's Excellence Strategy (\href{https://gepris.dfg.de/project/390783311}{EXC 2094 - 390783311}). During the preparation of this work, the authors used GPT-5.6 to assist with text structuring and language polishing of the original manuscript. The authors reviewed and edited the generated content and take full responsibility for the final text.

\subsection*{Code availability statement}
The numerical implementation of the \gls{gof} is made available in the open-source Python package \verb|cait|~\cite{Wagner2022,cait2026} starting from version \verb|1.3.0|. The \href{https://cait.readthedocs.io/en/1.3.x/documentation/versatile/analysis_objects.html#cait.versatile.GOF}{\texttt{cait.versatile.GOF}} class constructs the filter for a polynomial, exponential, or arbitrary array baseline basis, which is natively supported by, for example, the \gls{of} amplitude reconstruction and triggering functions \href{https://cait.readthedocs.io/en/1.3.x/documentation/versatile/functions.html#cait.versatile.OFPulseHeight}{\texttt{cait.versatile.OFPulseHeight}} and \href{https://cait.readthedocs.io/en/1.3.x/documentation/versatile/functions.html#cait.versatile.trigger_of}{\texttt{cait.versatile.trigger\_of}}.

\bibliographystyle{JHEP}
\bibliography{bibliography}

\end{document}